\documentclass[journal]{IEEEtran}
\usepackage{graphicx}

\ifCLASSINFOpdf
\else
\fi

\usepackage{amsmath}
\usepackage{amsfonts}
\usepackage{amssymb}

\usepackage{cite}
\usepackage{url}
\begin{document}
\title{Beam Tracking Under Motion-Model Mismatch for V2I ISAC}
\author{
Renhao Luo,~\IEEEmembership{Student Member,~IEEE},
Luping Xiang,~\IEEEmembership{Senior Member,~IEEE},
and Kun Yang,~\IEEEmembership{Fellow,~IEEE}%
\thanks{Renhao Luo is with the School of Information and
Communication Engineering, University of Electronic Science
and Technology of China, Chengdu 611731, China, e-mail: 202521010935@std.uestc.edu.cn.}%
\thanks{Luping Xiang and Kun Yang are with the State Key Laboratory of
Novel Software Technology, Nanjing University, Nanjing 210008, China,
and also with the Institute of Intelligent Networks and Communications
(NINE), the Collaborative Innovation Center of Novel Software Technology
and Industrialization, and the School of Intelligent Software and Engineering, Nanjing University, Suzhou Campus, Suzhou 215163, China, e-mail:
luping.xiang@nju.edu.cn; kunyang@nju.edu.cn.}%
}

\maketitle

\begin{abstract}
This letter investigates transient beam misalignment caused by abrupt vehicle maneuvers in millimeter-wave vehicle-to-infrastructure (V2I) integrated sensing and communication (ISAC) systems with periodic sensing. Such maneuvers can invalidate the assumed motion model between sensing updates, leading to rapidly accumulated prediction errors and communication degradation. To address this issue, we propose a maneuver-aware predictive beam tracking framework that integrates extended Kalman filter (EKF) prediction, normalized innovation squared (NIS)-based maneuver detection, adaptive sensing, and rate-oriented beamwidth control. During stable vehicle motion, periodic sensing is maintained while the vehicle state is predicted on a slot-by-slot basis to reduce sensing overhead. Once the NIS indicates a motion-model mismatch, the roadside unit temporarily switches to slot-by-slot sensing and broadens the beam to accommodate the enlarged angular uncertainty. The beamwidth is subsequently optimized and progressively narrowed as tracking accuracy recovers, after which periodic sensing is resumed. Simulation results show that, compared with fixed-interval periodic sensing without maneuver detection and adaptive beamwidth control, the proposed method requires only five additional sensing slots over 45 slots, while improving the average post-braking communication rate by 9.1\% and reducing the beam pointing error by 71.9\%.
\end{abstract}


\IEEEpeerreviewmaketitle

\section{Introduction}
\IEEEPARstart{I}{ntegrated} sensing and communication (ISAC)
enables a roadside unit (RSU) to simultaneously transmit data
and track vehicles by sharing spectrum, hardware, and
waveforms \cite{liu2022isac}. Combined
with mmWave transmission and large antenna arrays, ISAC
uses high-gain narrow beams to support high
 communication rate and accurate vehicle sensing. However, their
limited angular coverage makes beam alignment sensitive to
vehicle motion and beam pointing errors
\cite{giordani2019beam}. Frequent beam scanning maintains
alignment but incurs considerable training overhead, whereas
less frequent updates may cause array gain loss and communication rate degradation. 
Therefore, predicting the vehicle motion states
from sensing measurements is an effective way to reduce beam
management overhead in mmWave V2I systems \cite{liu2020predictive}.

Existing predictive beam tracking methods exploit the
temporal correlation of vehicle motion by applying Kalman
filtering, extended Kalman filtering (EKF), or trajectory
extrapolation to predict future vehicle states and update
beam directions proactively \cite{liu2020predictive}. Periodic ISAC studies optimize sensing schedules and beamforming to balance sensing requirements and communication performance \cite{meng2022periodic,zhou2024dynamic}. These predictive methods primarily handle gradually
accumulated prediction uncertainty, whereas an abrupt maneuver
may invalidate the assumed motion model within a few slots
\cite{barshalom2001,blom1988imm}. In this case,
simply updating the predicted beam direction at a fixed sensing
interval cannot promptly prevent transient beam misalignment. To further improve target coverage under prediction errors, Du \textit{et al.} adjusted the beamwidth in real time according to the spatial extent of the extended vehicle target and its communication receiver \cite{du2023v2i}. Zhou \textit{et al.} used the predictive error ellipses of the vehicle and its scatterers for beam establishment and adaptive beam adjustment \cite{zhou2026ellipse}. However, they do not specifically address abrupt mismatch between the assumed model and the actual vehicle dynamics. Innovation-based statistical tests can identify
motion-model inconsistency, while interacting multiple model
(IMM) filters can estimate maneuvering-target states
\cite{barshalom2001,blom1988imm}. However, the
resulting maneuver information is rarely used to
 control oth sensing and communication
beams. A misaligned link can be restored through beam rescanning or
feedback-assisted retraining \cite{giordani2019beam,va2016beam}, but these methods
introduce additional delay and underuse ISAC measurements.  

We develop a maneuver-aware predictive beam tracking framework for periodic-sensing V2I ISAC systems. Unlike conventional predictive tracking schemes that mainly account for prediction uncertainty under an assumed motion model, the proposed framework explicitly identifies abrupt motion-model mismatch through the NIS of the EKF innovation and uses the detection result to trigger beam-tracking adaptation. The innovations of this work are summarized in Table~\ref{tab:contribution_comparison}, with the main contributions outlined as follows:
\begin{itemize}
    \item We propose an NIS-triggered joint sensing and beamwidth adaptation mechanism. The RSU maintains periodic sensing in stable motion and switches
to slot-by-slot sensing with adaptive beam broadening upon
maneuver detection to mitigate transient beam misalignment caused by the maneuver.
    \item We design a rate-oriented adaptive beamwidth control strategy that enables smooth recovery from maneuver-induced misalignment. The beamwidth and beamformer are jointly selected to maximize the expected communication rate under angular-coverage constraints, allowing the beam to progressively return to its natural width as tracking accuracy recovers. Simulations show a 9.1\% improvement in the average post-braking communication rate and a 71.9\% reduction in beam pointing error over fixed-interval periodic sensing, with only five additional sensing slots.
\end{itemize}

The rest of this letter is organized as follows.
Section~II introduces the system model. Section~III presents
the NIS-based maneuver detection and adaptive beamwidth
control method. Section~IV formulates and solves the
beam-optimization problem. Section~V presents the simulation
results, and Section~VI concludes this letter.
\begin{table}[t]
\centering
\caption{Comparison With Related Methods}
\label{tab:contribution_comparison}
\renewcommand{\arraystretch}{1.15}
\setlength{\tabcolsep}{2.8pt}
\resizebox{\columnwidth}{!}{
\begin{tabular}{lccccc}
\hline
\textbf{Feature}
& \textbf{This work}
& \shortstack{\textbf{Predictive}\\\textbf{tracking}\\
\cite{liu2020predictive,meng2022periodic,zhou2024dynamic}}
& \shortstack{\textbf{Prediction-uncertainty-based}\\\textbf{beam adjustment}\\
\cite{du2023v2i,zhou2026ellipse}}
& \shortstack{\textbf{Maneuver}\\\textbf{tracking}\\
\cite{barshalom2001,blom1988imm}}\\
\hline

State prediction for beam steering
& $\checkmark$
& $\checkmark$
& $\checkmark$
&
& \\

Prediction-uncertainty-aware coverage
& $\checkmark$
&
& $\checkmark$
&
& \\

Motion-model mismatch detection
& $\checkmark$
&
&
& $\checkmark$
& \\

Maneuver-triggered sensing switch
& $\checkmark$
&
&
&
& \\

Rate-oriented beamwidth control
& $\checkmark$
&
& 
&
& \\

Closed-loop sensing--beam control
& $\checkmark$
&
&
&
& \\
\hline
\end{tabular}}
\end{table}

\section{System Model}
\begin{figure}[t]
    \centering
    \includegraphics[width=\columnwidth]
    {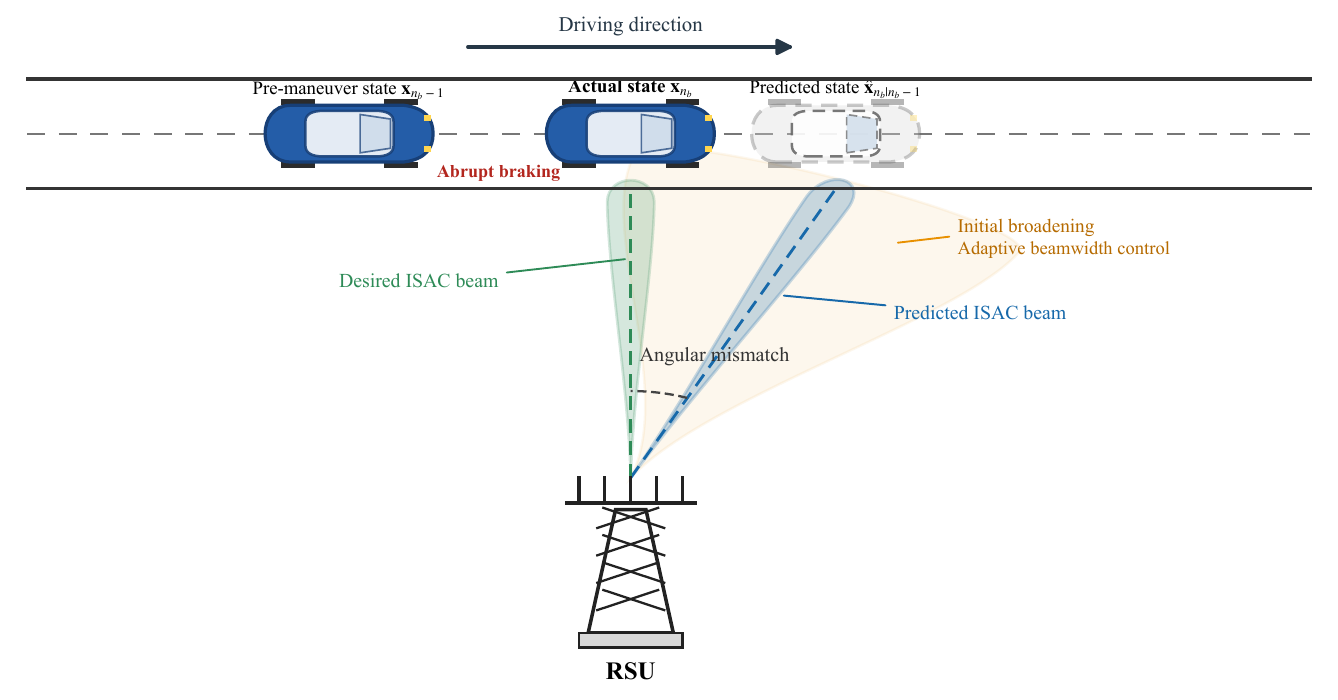}
    \caption{System model.}
    \label{fig:system_model}
\end{figure}

As shown in Fig.~\ref{fig:system_model}, we consider a
single-vehicle V2I ISAC system, where an RSU equipped with
$N_{\mathrm{t}}$ transmit antennas and $N_{\mathrm{r}}$
receive antennas serves a vehicle moving along a straight
road. The RSU transmits a directional ISAC beam to deliver
downlink data, while the vehicle-reflected echo is used to
estimate its state. The ULA
axis is parallel to the road, and the azimuth angle
$\theta_n$ is measured from the positive road direction.
 During stable vehicle motion, the RSU uses the EKF to obtain
the vehicle state prediction
$\hat{\boldsymbol{x}}_{n_b|n_b-1}$ and transmits the corresponding
predicted ISAC beam. When abrupt braking occurs, the actual vehicle state $\boldsymbol{x}_{n_b}$ deviates
from the predicted state $\hat{\boldsymbol{x}}_{n_b|n_b-1}$, resulting in an angular mismatch and beam misalignment. This misalignment reduces the array gain, sensing signal-to-noise ratio (SNR), 
and communication rate.

The observation period is divided into time slots of duration
$\Delta T$. The RSU transmits an ISAC beam and receives the
vehicle-reflected echo in every slot. During stable vehicle
motion, periodic sensing is performed with a sensing interval
$I_{\mathrm{s}}$, where $I_{\mathrm{s}}$ denotes the number
of slots between two consecutive sensing operations. In a
scheduled sensing slot, the received echo is processed to
obtain the measurement, which is used to correct the
predicted vehicle state. The corrected state
is then used to predict the vehicle state in the next slot. Between two consecutive sensing
slots, the received echoes are not used to correct vehicle state predictions, and
the vehicle state is predicted slot by slot using the assumed
motion model.

Let $\theta_n$, $d_n$, $v_n$, and $a_n$ denote the vehicle azimuth angle, distance, velocity, and acceleration in slot $n$,
respectively. The vehicle state is
$\boldsymbol{x}_n=[\theta_n,d_n,v_n,a_n]^T$.

\subsection{ISAC Signal Model}
Let $s_n(t)\sim\mathcal{CN}(0,1)$ denote the ISAC symbol transmitted in
slot $n$. The transmit signal is
\begin{equation}
\boldsymbol{q}_n(t)=\boldsymbol{w}_n s_n(t),
\end{equation}
where $\boldsymbol{w}_n\in\mathbb{C}^{N_{\mathrm t}\times1}$ is the
transmit beamforming vector, and $P_T$ denotes the maximum
transmit power of the RSU. Accordingly,
$\|\boldsymbol {w}_n\|_2^2\leq P_T$.

The line of sight (LoS) communication channel is
modeled as \cite{liu2020predictive} 
\begin{equation}
\boldsymbol{h}_n
=
\frac{\alpha_0}{d_n}
e^{-j2\pi d_n/\lambda}
\boldsymbol{a}(\theta_n),
\end{equation}
where $\alpha_0$ is the path loss at a reference unit distance and $\lambda$ is the wavelength. The
transmit steering vector is
\begin{equation}
\boldsymbol {a}(\theta)
=
\left[
1,
e^{j2\pi\Delta d\cos\theta/\lambda},
\ldots,
e^{j2\pi(N_{\mathrm t}-1)\Delta d\cos\theta/\lambda}
\right]^T,
\end{equation}
where $\Delta d$ represents the gap between two neighboring antennas. The receive
steering vector $\boldsymbol {b}(\theta)\in\mathbb C^{N_{\mathrm r}}$
has the same form as $\boldsymbol {a}(\theta)$, with
$N_{\mathrm t}$ replaced by $N_{\mathrm r}$.
The signal received by the vehicle is \cite{liu2020predictive} 
\begin{equation}
y_n(t)=\boldsymbol{h}_n^H\boldsymbol{q}_n(t)+z_{c}(t),
\end{equation}
where $z_{c}(t)\sim\mathcal{CN}(0,\sigma_c^2)$. The received SNR is
$\gamma_n=|\boldsymbol {h}_n^{H}\boldsymbol {w}_n|^2/
\sigma_c^2$. Accordingly, the achievable
communication rate is
\begin{equation}
R_n=\log_2(1+\gamma_n).
\label{eq:communication_rate}
\end{equation}
Meanwhile, the echo received by the RSU is
\begin{equation}
\boldsymbol{r}_n(t)=
\beta_n e^{j2\pi\mu_n t}
\boldsymbol {b}(\theta_n)\boldsymbol {a}^H(\theta_n)
\boldsymbol {q}_n(t-\tau_n)+\boldsymbol {z}_{r}(t),
\end{equation}
where \(\beta_n\), \(\tau_n=2d_n/c\), and \(\mu_n=2v_n\cos(\theta_n)/\lambda\) denote the reflection coefficient, time delay, and Doppler frequency, respectively. The vector \(\boldsymbol {z}_{r}(t)\sim\mathcal{CN}(\boldsymbol0,\sigma_r^2\mathbf {I}_{N_r})\) denotes the AWGN at the radar receiver. After matched filtering, a processing gain \(G_m\) is obtained. The resulting echo SNR is
\begin{equation}
\rho_n=
\frac{G_m|\beta_n|^2
|\boldsymbol {a}^H(\theta_n)\boldsymbol {w}_n|^2}{\sigma_r^2}.
\end{equation}

\subsection{Vehicle State and Measurement Model}
The RSU adopts a constant-acceleration (CA) model for
short-term motion prediction, while an abrupt acceleration
change is treated as a maneuver that causes a transient
model mismatch:
\begin{equation}
\boldsymbol {x}_n=\mathcal F(\boldsymbol {x}_{n-1})+\boldsymbol {u}_n,
\qquad
\boldsymbol {u}_n\sim\mathcal N(\boldsymbol 0,\mathbf Q_n),
\end{equation}
where $\mathbf{Q}_{n}$ is the process-noise covariance matrix.
Let
\begin{equation}
\Delta p_n=v_{n-1}\Delta T+
\frac{1}{2}a_{n-1}\Delta T^2.
\end{equation}Following the short-slot vehicle motion model in
\cite{liu2020predictive}, the state evolution is approximated
as 
\begin{equation}
\begin{aligned}
\theta_n&=\theta_{n-1}
+\frac{\Delta p_n\sin\theta_{n-1}}{d_{n-1}}+u_{\theta,n},\\
d_n&=d_{n-1}
+\Delta p_n\cos\theta_{n-1}+u_{d,n},\\
v_n&=v_{n-1}+a_{n-1}\Delta T+u_{v,n},\\
a_n&=a_{n-1}+u_{a,n}.
\end{aligned}
\end{equation}
In a sensing slot, the RSU obtains the measurement vector
\begin{equation}
\boldsymbol {z}_n=
[\hat{\theta}_n,\hat{\tau}_n,\hat{\mu}_n]^{\mathrm T}
=\mathcal H(\boldsymbol {x}_n)+\boldsymbol {e}_n,
\end{equation} where
\begin{equation}
\mathcal H(\boldsymbol {x}_n)=
\left[
\theta_n,\frac{2d_n}{c},
\frac{2f_cv_n\cos\theta_n}{c}
\right]^T,
\qquad
\boldsymbol {e}_n\sim\mathcal N(\boldsymbol0,\mathbf M_n),
\end{equation} $\mathbf{M}_n$ is the measurement noise covariance
matrix. 

Acceleration is not included in \(\boldsymbol {z}_n\) because it is not directly measured from a single radar echo. The measurement-error variances are approximated by the
corresponding Cramér--Rao bounds (CRBs)
\cite{liu2022limits}.

\section{NIS-Based Maneuver Detection and Adaptive Beamwidth Control}
\begin{figure}[t]
    \centering
    \includegraphics[width=\columnwidth]
    {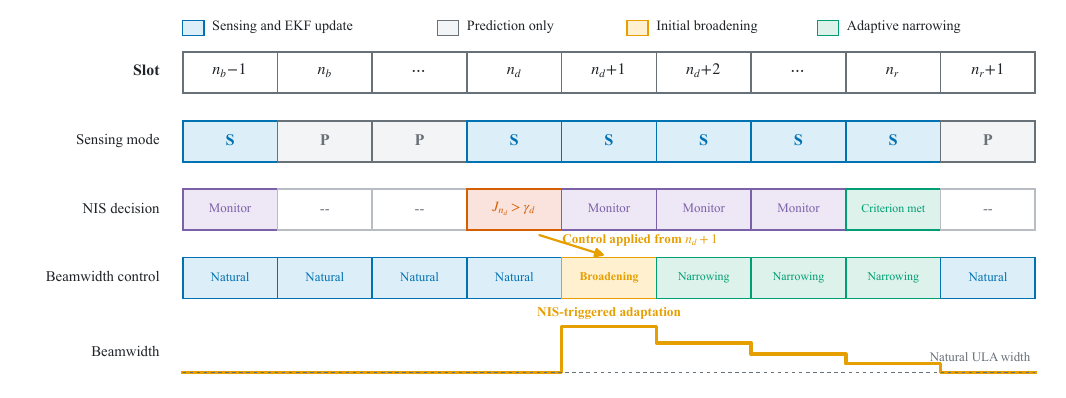}
    \caption{NIS-based maneuver detection and adaptive beamwidth control.} 
    \label{fig:frame}
\end{figure}
To address the prediction error caused by abrupt
motion-model mismatch, we develop an NIS-based maneuver
detection and adaptive beamwidth control method. As
illustrated in Fig.~\ref{fig:frame}, the abrupt braking starts at
the unknown slot $n_b$ and is identified at the first
subsequent sensing slot $n_d$. The detection result is applied from slot $n_d+1$. The RSU then switches from
periodic sensing to slot-by-slot sensing and adaptively
controls the beamwidth until the return criterion is satisfied
in slot $n_r$. Periodic sensing is resumed from slot
$n_r+1$.
\subsection{NIS-Based Maneuver Detection}
Let ${\boldsymbol{x}}_{n-1|n-1}$ and
$\mathbf{P}_{n-1|n-1}$ denote the state estimate
and its error covariance in slot $n-1$, respectively. Following the standard EKF recursion
\cite{barshalom2001}, the predicted state $\hat{\boldsymbol{x}}_{n|n-1}$ and its error
covariance  $\mathbf{P}_{n|n-1}$ in slot $n$ are given by
\begin{align}
\hat{\boldsymbol{x}}_{n|n-1}
&=
\mathcal{F}\!\left(
\hat{\boldsymbol{x}}_{n-1|n-1}
\right), \\
\mathbf{P}_{n|n-1}
&=
\mathbf{F}_{n}
\mathbf{P}_{n-1|n-1}
\mathbf{F}_{n}^{T}
+\mathbf{Q}_{n},
\end{align}
where $\mathbf{F}_{n}$ is the state-transition Jacobian.

When a sensing measurement $\boldsymbol{z}_n$ is available, the
innovation vector is calculated as
\begin{equation}
\boldsymbol{\nu}_n
=
\boldsymbol{z}_n-
\boldsymbol{\mathcal{H}}\!\left(\hat{\boldsymbol{x}}_{n|n-1}\right).
\end{equation}
The innovation covariance is then given by
\begin{equation}
\mathbf{S}_n
=
\mathbf{H}_n
\mathbf{P}_{n|n-1}
\mathbf{H}_n^{T}
+\mathbf{M}_n,
\end{equation}
where $\mathbf H_n$ is the measurement Jacobian.
The state estimate and error covariance are then obtained
using the standard EKF measurement update. 
The NIS is used as the
maneuver detection statistic \cite{barshalom2001}:
\begin{equation}
J_n
=
\boldsymbol{\nu}_n^{T}
\mathbf{S}_n^{-1}
\boldsymbol{\nu}_n.
\end{equation}
$J_n$ approximately follows
a chi-square distribution with $m=3$ degrees of freedom \cite{barshalom2001}.
Although acceleration is included in the state vector, it is
not directly measured. Therefore, $m$ is determined by $\hat\theta_n$, $\hat\tau_n$, and $\hat\mu_n$. 

For a prescribed false-alarm probability \(\delta\), the
detection threshold is selected as
\begin{equation}
\gamma_d
=
F_{\chi_m^2}^{-1}(1-\delta),
\end{equation}
where $F_{\chi_m^2}^{-1}(\cdot)$ is the inverse cumulative
distribution function of the chi-square distribution. A
maneuver is identified when
\begin{equation}
{J_{n_d}}>\gamma_d.
\end{equation}

\subsection{Maneuver-Aware Adaptive Beamwidth Control}
When the NIS exceeds the detection threshold in sensing
slot $n_d$, the RSU activates the adaptive beamwidth control
mode and switches to slot-by-slot sensing. 

For each slot $n\geq n_d+1$, the minimum beamwidth is
calculated as
\begin{equation}
B_n^{\mathrm{min}}
=
\min
\left\{
B^{\max},
\max
\left[
B_n^{\mathrm{nat}},
2\left(
|\nu_{\theta,n-1}|
+
\ell\sigma_{\theta,n|n-1}
\right)
\right]
\right\},
\label{eq:coverage_width}
\end{equation}
where
\begin{equation}
\sigma_{\theta,n|n-1}
=
\sqrt{
\left[
\mathbf P_{n|n-1}
\right]_{1,1}
}.
\end{equation}
Here, $B^{\max}$ is the maximum allowable beamwidth,
$B_n^{\mathrm{nat}}$ is the natural ULA beamwidth, and
$\ell$ determines the uncertainty margin. The angular
innovation accounts for the directional mismatch caused by
the motion-model change, while
$\sigma_{\theta,n|n-1}$ describes the angle prediction
uncertainty in the transmission slot. 

Before full beam
realignment, the reduced echo SNR may make the instantaneous angular innovation sensitive to measurement noise. To avoid an abrupt beamwidth change, the feasible interval is
defined as
\begin{align}
B_n^{\mathrm{L}}
&=
\begin{cases}
B_n^{\min}, & n=n_d+1,\\
\max\left\{
B_n^{\min},
\rho_{\mathrm{L}}B_{n-1}^{\star}
\right\}, & n>n_d+1,
\end{cases}\\
B_n^{\mathrm{U}}
&=
\begin{cases}
B^{\max}, & n=n_d+1,\\
\max\left\{
B_n^{\mathrm{L}},
\rho_{\mathrm{U}}B_{n-1}^{\star}
\right\}, & n>n_d+1,
\end{cases}
\end{align}
where
$0<\rho_{\mathrm{L}}<\rho_{\mathrm{U}}<1$ control the
beamwidth variation between adjacent slots. The candidate beamwidth set in slot $n$ is $\mathcal B_n
=
\{B_{n}^{(1)},B_{n}^{(2)},\ldots,B_{n}^{(Q)}\}
\subseteq
[B_n^{\mathrm L},B_n^{\mathrm U}]
\label{eq:candidate_set}$, 
where $B_{n}^{(q)}$ denotes the $q$th candidate and
$B_n^\star$ denotes the selected beamwidth by the rate-oriented optimization presented
in Section~\ref{sec:problem}.

After a maneuver, the mismatch between the assumed motion
model and the vehicle dynamics increases the angular
innovation and hence $B_n^{\min}$. The first controlled beam
is therefore broadened. Slot-by-slot sensing subsequently
reduces the innovation and prediction uncertainty, allowing
the optimized beamwidth to progressively approach its
natural value.

The RSU returns to periodic sensing from slot $n_r+1$ when
$J_{n_r}\leq\gamma_{\mathrm d}$ and
$B_{n_r}^{\star}\leq
(1+\epsilon_B)B_{n_r}^{\mathrm{nat}}$, 
where $\epsilon_B$ is a small
beamwidth tolerance. 
\section{Problem Formulation and Solution}
\label{sec:problem}

Based on the minimum beamwidth derived from the angular
innovation and EKF prediction uncertainty in Section~III,
this section jointly selects the beamwidth and beamformer to
maximize the expected communication rate while maintaining
the required angular coverage.

\subsection{Problem Formulation}
For each candidate $B_n^{(q)}\in\mathcal B_n$, define the angular
 coverage sector
$\Omega_n^{(q)}=[\hat\theta_{n|n-1}-B_n^{(q)}/2,
\hat\theta_{n|n-1}+B_n^{(q)}/2]$ and its $M$-point grid
$\Theta_n^{(q)}=\{\vartheta_{n,m}^{(q)}\}_{m=1}^{M}$.
The predicted angular distribution is represented by $G$
samples as
$\theta_{n,g}
=
\hat{\theta}_{n|n-1}+\Delta\theta_g$, 
$\qquad g=1,\ldots,G$.
The normalized Gaussian weights satisfy
$p_g\propto\exp[-\Delta\theta_g^2/
(2\sigma_{\theta,n|n-1}^2)]$ and
$\sum_{g=1}^{G}p_g=1$.

Define $\mathbf H_{n,g}
=
\boldsymbol {h}_{n,g}\boldsymbol {h}_{n,g}^{ H}$ and 
$\mathbf W_{n}^{(q)}
=
\boldsymbol {w}_{n}^{(q)}\left(\boldsymbol{w}_n^{(q)}\right)^{H}$,
where $\boldsymbol {h}_{n,g}$ is obtained from the channel model
in Section~II at angle $\theta_{n,g}$ and 
$\boldsymbol {w}_{n}^{(q)}$ is the beamformer corresponding
to $B_{n}^{(q)}$. The expected communication rate is
\begin{equation}
\bar R_{n}^{(q)}(\mathbf W_{n}^{(q)})
=
\sum_{g=1}^{G}p_g
\log_2
\left(
1+
\frac{
\operatorname{tr}
(\mathbf H_{n,g}\mathbf W_{n}^{(q)})
}{
\sigma_{\mathrm c}^{2}
}
\right).
\label{eq:expected_rate}
\end{equation}

Let
$\mathbf A(\vartheta)
=
{\boldsymbol {a}}(\vartheta)\boldsymbol {a}^{\mathrm H}(\vartheta).$
The joint beamwidth-selection and beam-design problem is
formulated as
\begin{subequations}
\label{prob:beam_design}
\begin{align}
\max_{\mathbf W_n^{(q)}}\quad&
\bar R_n^{(q)}(\mathbf W_n^{(q)})
\label{prob:beam_objective}\\
\mathrm{s.t.}\quad&
\operatorname{tr}(\mathbf W_n^{(q)})\leq P_{\mathrm T},
\quad
\mathbf W_n^{(q)}\succeq\mathbf 0,
\label{prob:beam_power}\\
&
\operatorname{tr}\!\left(
\mathbf A(\vartheta_{n,m}^{(q)})
\mathbf W_n^{(q)}
\right)
\geq
G_{\min}(B_n^{(q)}),
\quad m=1,\ldots,M,
\label{prob:beam_coverage}\\
&
\operatorname{rank}(\mathbf W_n^{(q)})=1.
\label{prob:beam_rank}
\end{align}
\end{subequations}
Constraint~\eqref{prob:beam_coverage} maintains the required
minimum gain over the discretized angular sector
$\Theta_n^{(q)}$.
\subsection{Problem Solution}

An outer search is performed over the $Q$ candidate
beamwidths. For each fixed $B_n^{(q)}$, we remove the
rank-one constraint \eqref{prob:beam_rank}. The resulting
semidefinite relaxation retains the objective and the other
constraints in \eqref{prob:beam_design} and is solved using
CVX \cite{luo2010sdr,cvx2014}. If the relaxed solution
$\mathbf W_n^{(q)\star}$ is rank one, its beamformer is
obtained from the principal eigenpair. Otherwise, Gaussian
randomization is used to generate rank-one candidates
\cite{sidiropoulos2006multicast}. Each randomized beamformer is
power-normalized and checked against
\eqref{prob:beam_power} and \eqref{prob:beam_coverage}.
A beamwidth candidate is discarded if no feasible rank-one
beamformer is recovered. Finally, among all feasible
beamwidth--beamformer pairs, the one attaining the largest
expected communication rate is selected as
$(B_n^\star,\boldsymbol w_n^\star)$. The resulting solution
is feasible but generally suboptimal because the SDR upper
bound need not be attainable under the rank-one constraint.
\section{Simulation Results}
We consider a single-vehicle V2I ISAC system over 45 slots
with $\Delta T=0.1$ s. The carrier frequency, antenna
spacing, and transmit power are $f_{c}=30$ GHz,
$\Delta d=\lambda/2$, and $P_{T}=1$ W,
respectively. The initial vehicle angle, distance, velocity,
and acceleration are $170.67^\circ$, $61.71$ m, $18.55$ m/s,
and $0.5$ m/s$^2$, while the perpendicular RSU-to-road
distance is 10 m. Braking starts in slot 30 with an
acceleration of $-12$ m/s$^2$. Unless otherwise specified,
$N_{t}=N_{r}=N=32$,
$I_{\mathrm s}=4$, $B^{\max}=15^\circ$, and $\ell=3$.
 We set $Q=5$, $G=21$, and $M=9$. The beamwidth
control parameters are set to $\rho_{L}=0.85$,
$\rho_{U}=0.95$. The measurement-noise covariance follows an SNR-dependent
CRB model \cite{liu2022limits}. The NIS threshold is
$\gamma_{d}=11.34$, corresponding to three
measurement variables and a false-alarm probability of 0.01.
The proposed method is compared with slot-by-slot sensing,
periodic tracking with $I_{\mathrm s}\in\{2,4,6\}$, and an
additional $I_{\mathrm s}=4$, $N=40$ configuration.

\begin{figure}[t]
    \centering
    \includegraphics[width=\columnwidth]
    {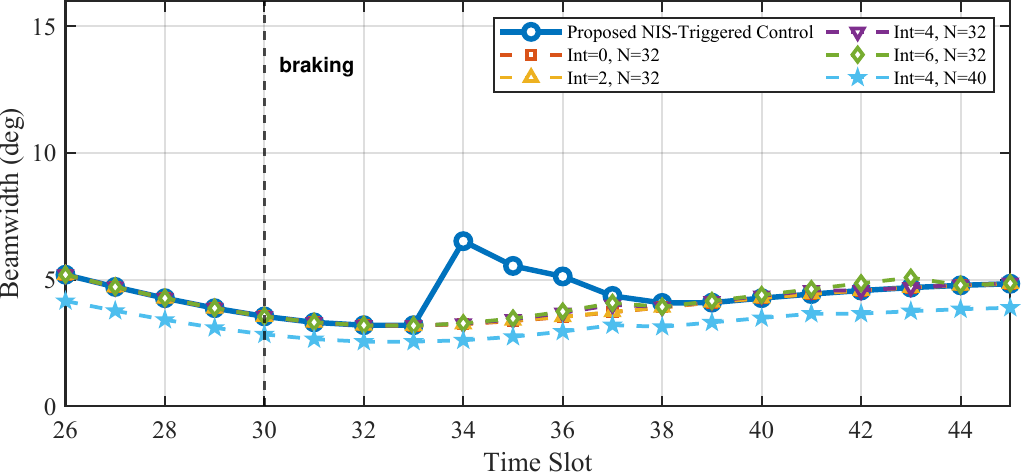}
    \caption{Beamwidth comparison around the braking event.}
    \label{fig:beamwidth}
\end{figure}
Fig.~\ref{fig:beamwidth} shows the beamwidth variation. After
the maneuver is detected in slot 33, the proposed method
increases the beamwidth from $3.20^\circ$ to $6.52^\circ$ in
slot 34 and progressively narrows it as the innovation and
prediction uncertainty decrease. The baselines remain near
their natural ULA widths because they do not perform
maneuver-aware beamwidth control, while the $N=40$
configuration has a narrower natural beam due to its larger
array.
\begin{figure}[t]
    \centering
    \includegraphics[width=\columnwidth]
    {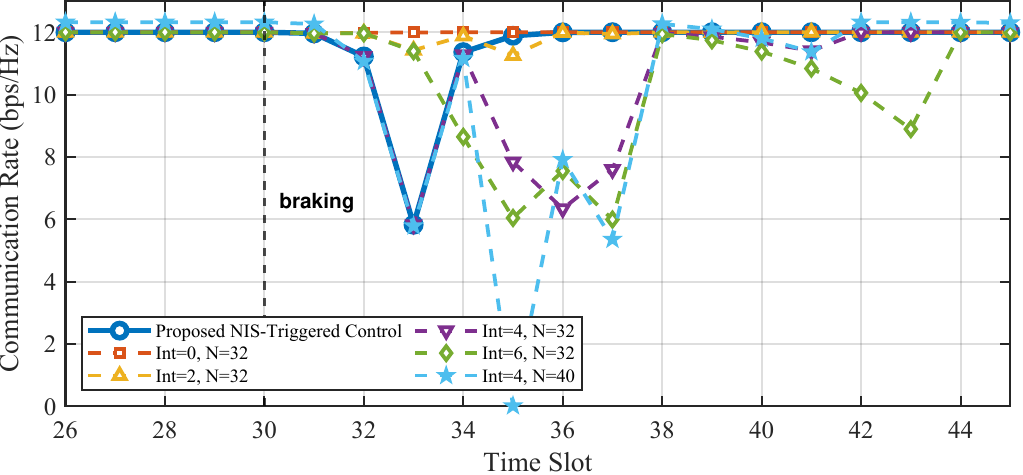}
    \caption{Communication rate comparison around the braking event.}
    \label{fig:communication_rate}
\end{figure}

Fig.~\ref{fig:communication_rate} compares the communication
rates. The periodic
baselines exhibit sawtooth fluctuations because each sensing
operation temporarily corrects the beam direction, after which
the motion-model mismatch accumulates again. For the proposed method, the communication rate first decreases because
the braking maneuver occurs between two scheduled sensing
slots and the beam remains directed toward the mismatched predicted direction. After the NIS detects the maneuver, the
beam is broadened from the next slot, which initially disperses
the array gain but prevents further loss of vehicle coverage.
Slot-by-slot sensing then corrects the beam direction and
supports gradual beam narrowing, causing the communication
rate to recover steadily. A shorter sensing interval provides
more frequent prediction state update and therefore maintains
a higher and more stable communication rate, while a longer
interval allows the motion-model mismatch to accumulate, resulting in deeper communication rate degradation and stronger
sawtooth fluctuations. Over slots 30–45, the proposed method
increases the average post-braking communication rate from
10.559 to 11.516 bps/Hz relative to the Is = 4, N = 32
baseline, corresponding to an improvement of approximately
9.1\%.
\begin{figure}[t]
    \centering
    \includegraphics[width=\columnwidth]
    {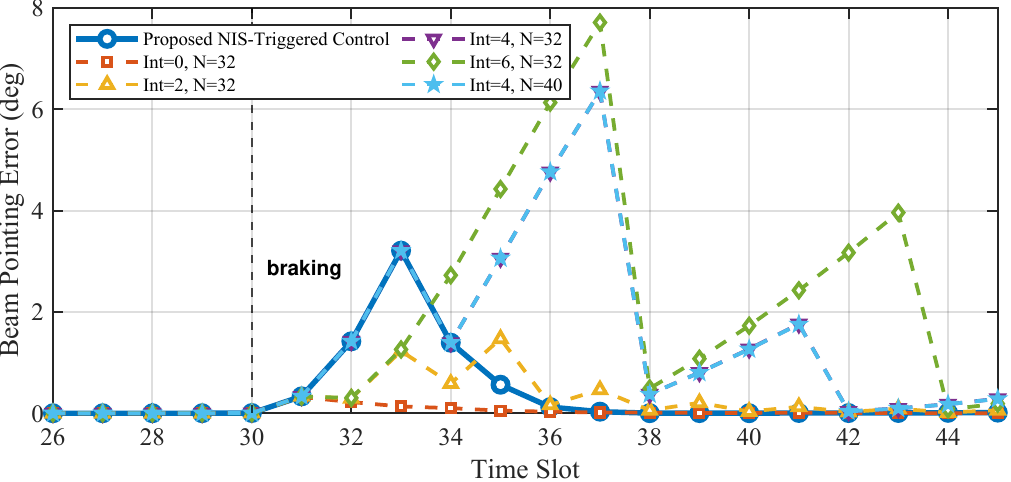}
    \caption{Beam pointing error comparison around the braking event.}
    \label{fig:error}
\end{figure}

Fig.~\ref{fig:error} shows a similar sawtooth trend
for the periodic baselines. 
After maneuver detection, the proposed method switches to slot-by-slot sensing and suppresses the
accumulated prediction error within several slots. Compared
with the $I_{\mathrm s}=4$, $N=32$ baseline, the proposed
method reduces the average post-braking beam pointinerror from
$1.584^\circ$ to $0.445^\circ$, corresponding to a reduction
of approximately $71.9\%$.
\begin{table}[t]
\centering
\caption{Sensing Performance and Resource Tradeoff}
\label{tab:resource_tradeoff}
\renewcommand{\arraystretch}{1.05}
\setlength{\tabcolsep}{2.2pt}
\resizebox{\columnwidth}{!}{
\begin{tabular}{c c c c c c}
\hline
Scheme & $I_{\mathrm s}$ & $N$ & Beam Pointing Error (deg) & $L_{\mathrm s}$ (\%) & Complexity\\
\hline

Proposed
& 4
& 32
& 0.445
& 17 (37.8)
& $\mathcal O
\left(
L_{\mathrm s}N^2+
L_{\mathrm a}QI_{\mathrm{SDR}}N^6
\right)$\\

Continuous
& --
& 32
& 0.058
& 45 (100)
& $\mathcal O(L_{\mathrm s}N^2)$\\

Periodic
& 2
& 32
& 0.323
& 23 (51.1)
& $\mathcal O(L_{\mathrm s}N^2)$\\

Periodic
& 4
& 32
& 1.584
& 12 (26.7)
& $\mathcal O(L_{\mathrm s}N^2)$\\

Periodic
& 6
& 32
& 2.251
& 8 (17.8)
& $\mathcal O(L_{\mathrm s}N^2)$\\

Periodic
& 4
& 40
& 1.584
& 12 (26.7)
& $\mathcal O(L_{\mathrm s}N^2)$\\
\hline
\end{tabular}}
\end{table}

Table~\ref{tab:resource_tradeoff} summarizes the sensing
performance and resource tradeoff, where $L_{\mathrm s}$,
$L_{\mathrm a}$, $Q$, and $I_{\mathrm{SDR}}$ denote the
numbers of sensing slots, adaptation slots, candidate
beamwidths, and SDR iterations, respectively. Continuous
sensing achieves the lowest error but processes measurements
in every slot, whereas longer sensing intervals reduce the
cost at the expense of tracking accuracy. The proposed method
adds five sensing slots and SDP-based optimization relative
to the $I_{\mathrm s}=4$, $N=32$ baseline, but reduces the
beam pointing error by approximately $71.9\%$.
\section{Conclusion}
This letter proposed an NIS-triggered adaptive beamwidth
control method for motion-model mismatch in periodic-sensing
V2I ISAC systems. The method switches to slot-by-slot sensing
after maneuver detection and optimizes the beamwidth to
balance angular coverage and communication performance.
Simulation results verified improved tracking and
communication reliability with moderate sensing overhead.

\ifCLASSOPTIONcaptionsoff
  \newpage
\fi


\end{document}